# Music Emotion Recognition Using Interpretable MIDI Features: An Empirical Study of 6,000 XMIDI Files

**Abiola Mayokun Aderoju[1,*], Great Linus Etim[1], Adekunle Oyewumi Ojewande[2], Mba Obasi Odim[1]**

[1] Mountain Top University, Ibafo, Ogun State, Nigeria
[2] Federal University of Technology, Akure, Ondo State, Nigeria

[*] Corresponding author: amaderoju@mtu.edu.ng
ORCID (A. M. Aderoju): https://orcid.org/0009-0007-5867-1404

## Abstract

**Background.** Music conveys emotions such as joy, sadness and fear, and machine learning can help recognise them for music recommendation, film scoring and music generation. However, many models work on audio, where the musical cues behind a prediction are hard to identify. MIDI files record notes, timing, loudness and instruments directly, making interpretable analysis possible. This study examined whether machine learning models trained on interpretable MIDI features can distinguish 11 emotions.

**Methods.** We randomly sampled 6,000 files from the XMIDI dataset and retained 5,951 after cleaning and de-duplication. From each piece, 63 features describing basic statistics, key, harmony, rhythm, melody and instruments were extracted. Logistic regression, random forest, LightGBM and a multilayer perceptron were compared on 893 held-out pieces.

**Results.** LightGBM performed best, with 44.6% accuracy and a macro F1 of 0.449, against 0.134 for a genre-only baseline. Instrument and harmony features gave the largest gains. High and low arousal were separated with 82.1% accuracy, and 86.4% of macro F1 was retained on unseen genres.

**Conclusion.** Interpretable MIDI features carry useful information about emotion, with instrumentation and harmony adding the most to basic features. Larger samples are needed to confirm these findings.

## 1. Introduction

Music emotion recognition aims to predict the emotion that a piece of music expresses. It supports applications such as music recommendation, the selection of music for film and games, and systems that compose music with a chosen mood. Much of the existing work analyses sound recordings and the acoustic features computed from them [1]. Such features are useful for prediction, but they do not always correspond to the elements that musicians use to describe music.

MIDI files offer an alternative. Like sheet music, a MIDI file records which notes are played, when they begin, how long and how loudly they sound, and which instruments play them. Properties such as key, harmony and rhythm can therefore be measured directly, and the decisions of a machine learning model can be related to ideas that musicians already understand.

Progress in this area has been limited by the size of the available datasets. EMOPIA, for example, contains only 387 piano pieces [2]. The recently released XMIDI dataset is considerably larger, with 108,023 files labelled by emotion and genre [3]. A collection of this size creates new opportunities, but it also makes experiments slow, and an error in the method may remain hidden until the analysis is complete. Studying a smaller random sample first is a practical way to test the method.

This paper reports an empirical study based on a random sample of 6,000 XMIDI files. It asks whether interpretable MIDI features can separate 11 emotions better than simple baselines (RQ1), which groups of features contribute the most (RQ2), and whether performance holds on a genre that was absent from training (RQ3).

The study makes three contributions. First, every piece is described by features with a stated musical meaning, and the value added by each group of features is measured separately. Second, the models must separate 11 emotions across six genres, which is a finer and more varied task than in the earlier MIDI studies reviewed below. Third, two common sources of misleading results, duplicate files and genre, are examined directly and not left as assumptions.

## 2. Related work

Emotion in music is usually represented in one of two ways. Some studies assign separate labels, such as happy or sad, while others place emotion on two continuous scales: valence, from unpleasant to pleasant, and arousal, from calm to energetic [4]. Research in music psychology has linked these emotions to features of the music itself, including mode, tempo, pitch and loudness [5]. This link provides a basis for using measurable musical features to recognise emotion.

Machine learning with hand-designed features has already been applied to this task. Lin et al. extracted features from audio, lyrics and MIDI files, and found that MIDI features predicted valence better than audio features [6]. More recently, Sui et al. compared random forest and XGBoost with neural networks on 72 classical piano preludes, where a recurrent neural network gave the best results [7]. For data arranged as tables of features, however, tree-based models often perform better than deep learning, particularly on medium-sized datasets [8]. The best type of model for emotion in MIDI music is therefore not settled. The present study compares a linear model (logistic regression), two tree-based models (random forest and LightGBM) and a neural network (multilayer perceptron) on the same features.

Recent work on MIDI music has relied largely on neural networks pre-trained on large collections, such as MidiBERT-Piano [9] and MusicBERT [10]. Although these models can perform well, it is difficult to determine which musical properties influence their predictions. Several studies have therefore brought musical knowledge into the learning process. Qiu et al. trained emotion recognition alongside related tasks drawn from the structure of the music [11], while Xia et al. added explicit information about mode after finding that MidiBERT did not represent its relationship with emotion well [12]. Both reported improved results, which suggests that clearly defined musical features remain valuable.

The reliability of such results also depends on the data. Emotion and genre are often related, and models trained on one genre may perform poorly on another [13]. Music collections can also contain repeated files, so the same piece may appear in both the training and test sets and make performance look better than it is [14]. The present study differs from the work above in three respects. The MIDI studies by Qiu et al. and Xia et al. were evaluated on EMOPIA and VGMIDI, which are small and cover piano and video game music, and Sui et al. studied 72 piano preludes. Here, a larger and more varied sample is used, with 11 emotion labels. In addition, duplicate files are removed before the data are divided, and the models are tested on genres that were absent from training.

# 3. Methods

## 3.1 Data

We drew 6,000 files at random, with a fixed seed, from the 108,023 files in XMIDI. Each file name gives one emotion and one genre. The 11 emotions are angry, exciting, fear, funny, happy, lazy, magnificent, quiet, romantic, sad and warm, and the six genres are classical, country, jazz, pop, rock and traditional.

The sample was then cleaned in the steps shown in Table 1. Very short files were removed first, followed by repeated files. Where copies of the same piece carried different labels, all of them were removed, because the correct label could not be determined.

Duplicates were identified in two ways. First, an MD5 hash of the whole file was used to find files that were identical byte for byte. Second, a hash was computed from the pitched notes alone, using the pitch of each note and its start time rounded to 10 ms. This second check also finds copies that differ only in track order, loudness, note length or instrument. It does not find transposed versions, whose pitches differ, or rearrangements, whose notes differ. Such versions may therefore remain in the data.

**Table 1.** Data cleaning.

| Step | Files removed | Files left |
| --- | --- | --- |
| Random sample | – | 6,000 |
| Fewer than 10 pitched notes or shorter than 2 s | 2 | 5,998 |
| Copies with conflicting labels | 27 | 5,971 |
| Byte-identical files | 13 | 5,958 |
| Files with identical notes | 7 | 5,951 |

The final dataset contained 5,951 pieces. The emotions were unevenly represented, ranging from 1,184 exciting pieces to 135 magnificent pieces.

## 3.2 Features

Each piece was described by 63 features in six groups, summarised in Table 2. The basic group covers general properties such as duration, pitch, loudness and tempo. The other five groups describe key, harmony, rhythm, melody and loudness changes, and instruments. Key and mode were estimated with the Krumhansl–Kessler key profiles [15].

The MIDI files were read with a purpose-built reader. Drum notes were counted separately and did not enter the pitch, key, harmony or melody features. The melody was taken as the highest note at each onset. Harmony was measured at evenly spaced points through the piece, up to 400 per file. The definition and calculation of all 63 features are given in Appendix A.

**Table 2.** Feature groups.

| Group | Features | Examples |
| --- | --- | --- |
| Basic | 27 | Duration, note density, pitch, loudness, note length, tempo |
| Key | 6 | Major or minor mode, strength of the key |
| Harmony | 5 | Notes sounding together, dissonance, silence |
| Rhythm | 9 | Spacing of notes, off-beat notes, tempo changes |
| Melody and loudness | 7 | Stepwise motion, repeated notes, loudness range |
| Instruments | 9 | Share of notes for piano, guitar, strings, brass and drums |

### 3.3 Models and training

The data were divided into training (4,165 pieces), validation (893) and test (893) sets, stratified jointly by emotion and genre so that each set had a similar mix of both. Missing values were replaced by the training median, strongly skewed features were log-transformed, and all features were standardised. These steps used statistics from the training data only, so that no information from the test set influenced the models.

Four classifiers were compared: logistic regression, random forest [16], LightGBM [17] and a multilayer perceptron, which is a type of neural network. All of them used class weights so that rare emotions were not ignored. The final models were trained with two random seeds, except logistic regression, which was trained once.

The three sets had separate roles. The training set was used to fit the models. The validation set was used to choose the settings of each model from a small grid of three or four options, and to decide when to stop training LightGBM and the neural network. The test set was used only for the final evaluation. The selected settings were as follows: logistic regression with $C = 1$; random forest with 100 trees, no depth limit and at least one sample per leaf; LightGBM with a learning rate of 0.05, 63 leaves and at least 20 samples per leaf; and a neural network with hidden layers of 512, 256 and 128 units and a dropout rate of 0.4.

Two simple baselines were included for comparison. The first always predicts the most common emotion, and the second predicts emotion from the genre label alone. The second baseline shows how much could be achieved by recognising genre rather than emotion.

## 3.4 Evaluation

The main measure was macro F1, which ranges from 0 to 1 and gives every emotion equal weight regardless of how common it is. Accuracy is also reported. Confidence intervals (CIs) at the 95% level were computed from 300 bootstrap resamples of the test set, using the predictions from the first seed. Models were compared with a paired bootstrap and McNemar’s test, and p-values were adjusted with the Holm method to account for multiple comparisons.

Three further analyses were carried out. The first measured the contribution of each feature group by training LightGBM on the basic features together with one other group at a time.

The second tested generalisation to an unseen genre. Each of the six genres was held out in turn. All pieces of that genre were removed from the training and validation sets, the models were trained again on the other five genres, and they were then tested on the test pieces of the held-out genre. These scores were compared with those of the main models on the same test pieces, so the two conditions differ in training data and not in test data. Macro F1 was calculated for each genre and averaged over the six genres, and bootstrap resampling was carried out within each genre. The model settings and the feature scaling were those of the main experiment, which had used all six genres.

The third examined whether broad emotional dimensions are easier to recognise than individual emotions. The authors assigned each label to positive or negative valence and to high or low arousal, following Russell’s model [4], as shown in Table 3. Most labels have a clear position in the model. Two required judgement: magnificent was treated as positive and energetic because it suggests grandeur, and lazy as positive and calm because it suggests relaxation. Separate models were trained for valence and for arousal.

**Table 3.** Mapping of the 11 emotions to valence and arousal.

| Valence | Arousal | Emotions | Pieces |
| --- | --- | --- | --- |
| Positive | High | Exciting, happy, funny, magnificent | 2,783 |
| Negative | High | Angry, fear | 656 |
| Negative | Low | Sad | 500 |
| Positive | Low | Warm, romantic, quiet, lazy | 2,012 |

# 4. Results

## 4.1 Overall performance (RQ1)

All four models performed well above both baselines, as shown in Table 4. LightGBM achieved the highest scores, with an accuracy of 0.446 and a macro F1 of 0.449. The genre-only baseline reached a macro F1 of 0.134, which indicates that genre alone says little about the specific emotion of a piece.

**Table 4.** Test results for 11 emotions (893 pieces). Values after ± are standard deviations over two seeds.

| Model | Accuracy | Macro F1 |
| --- | --- | --- |
| Most common emotion | 0.199 | 0.030 |
| Genre only | 0.213 | 0.134 |
| Logistic regression | 0.401 | 0.402 |
| Random forest | 0.427 ± 0.007 | 0.403 ± 0.004 |
| Multilayer perceptron | 0.405 ± 0.025 | 0.411 ± 0.028 |
| LightGBM | 0.446 ± 0.000 | 0.449 ± 0.006 |

The advantage of LightGBM over random forest was 0.045 in macro F1 (95% CI 0.013 to 0.081). However, McNemar’s test, which compares the number of correct predictions, found no significant difference between the two models (Holm-adjusted $p = 0.43$). Their relative order should therefore be treated as uncertain.

These two results do not contradict each other, because they measure different things. Macro F1 gives each emotion equal weight, so better recognition of a few rare emotions can raise it noticeably. McNemar’s test counts every piece equally and is dominated by the common emotions. Balanced accuracy, which averages the recall of the 11 emotions, supports this reading: it was 0.456 for LightGBM and 0.390 for random forest, a wider gap than in overall accuracy (0.446 and 0.427). LightGBM thus appears to treat the emotions more evenly, without being clearly better in the total number of correct answers.

## 4.2 Contribution of feature groups (RQ2)

Figure 1 shows the effect of adding each feature group to the basic features. Every group improved the score. Instruments gave the largest gain (+0.085), followed by harmony (+0.076), although their confidence intervals overlapped and the study cannot establish which is more useful. The importance of instruments was also visible in the opposite test: removing them from the full set caused the largest loss, from 0.445 to 0.391.

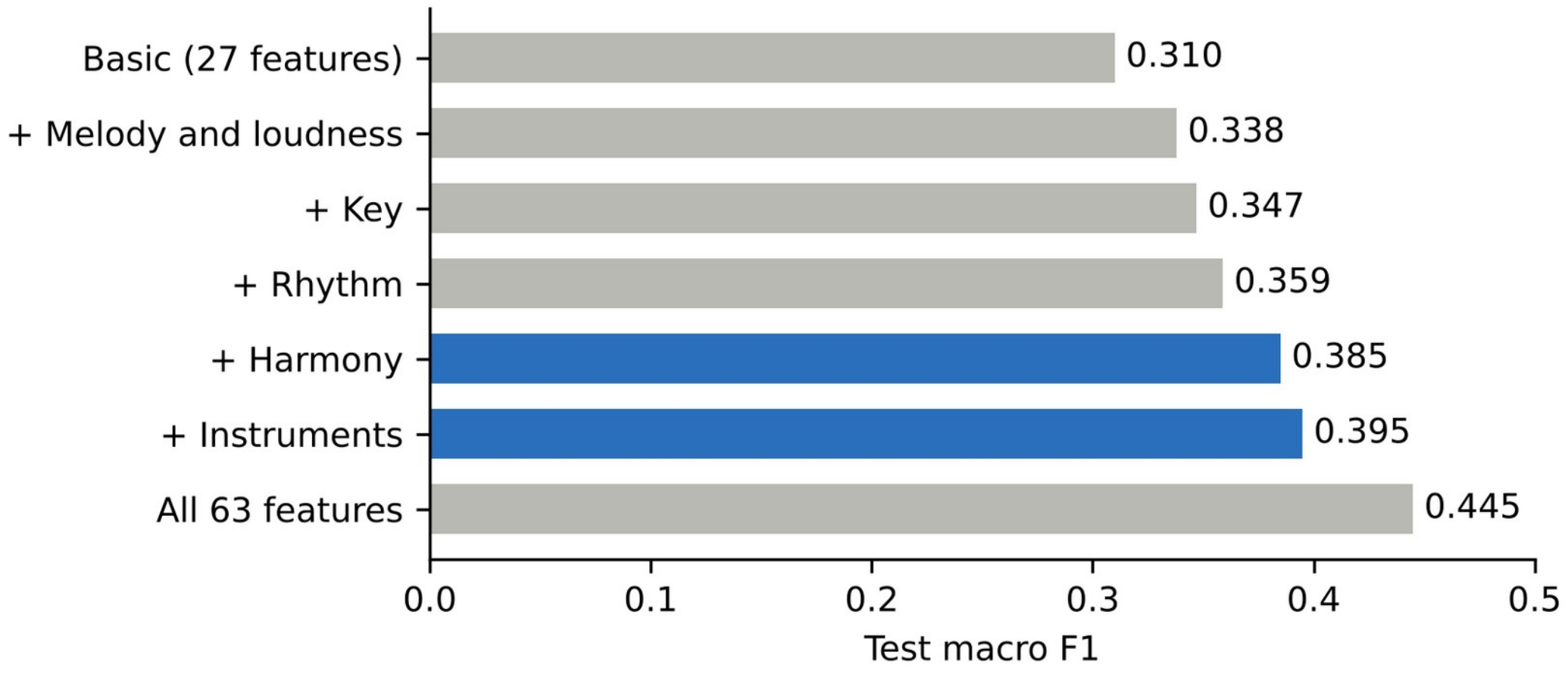

Figure 1. Test macro F1 of LightGBM when one feature group is added to the 27 basic features (first seed).

When features were examined individually, those describing note length differed most between emotions. Mean note length had the largest effect size ($ε^2 = 0.352$). The effect was similar when measured within genres (0.363), so it is unlikely to be explained by genre differences alone.

## 4.3 Results by emotion

Performance varied considerably between emotions (Figure 2). Lazy, angry and exciting pieces were recognised most often, while quiet pieces were the most difficult: they were labelled sad (41%) more often than quiet (26%). Happy pieces were frequently labelled exciting (25%), and warm pieces romantic (21%). Results for the rarest emotions are imprecise, since the test set contained only about 20 magnificent pieces.

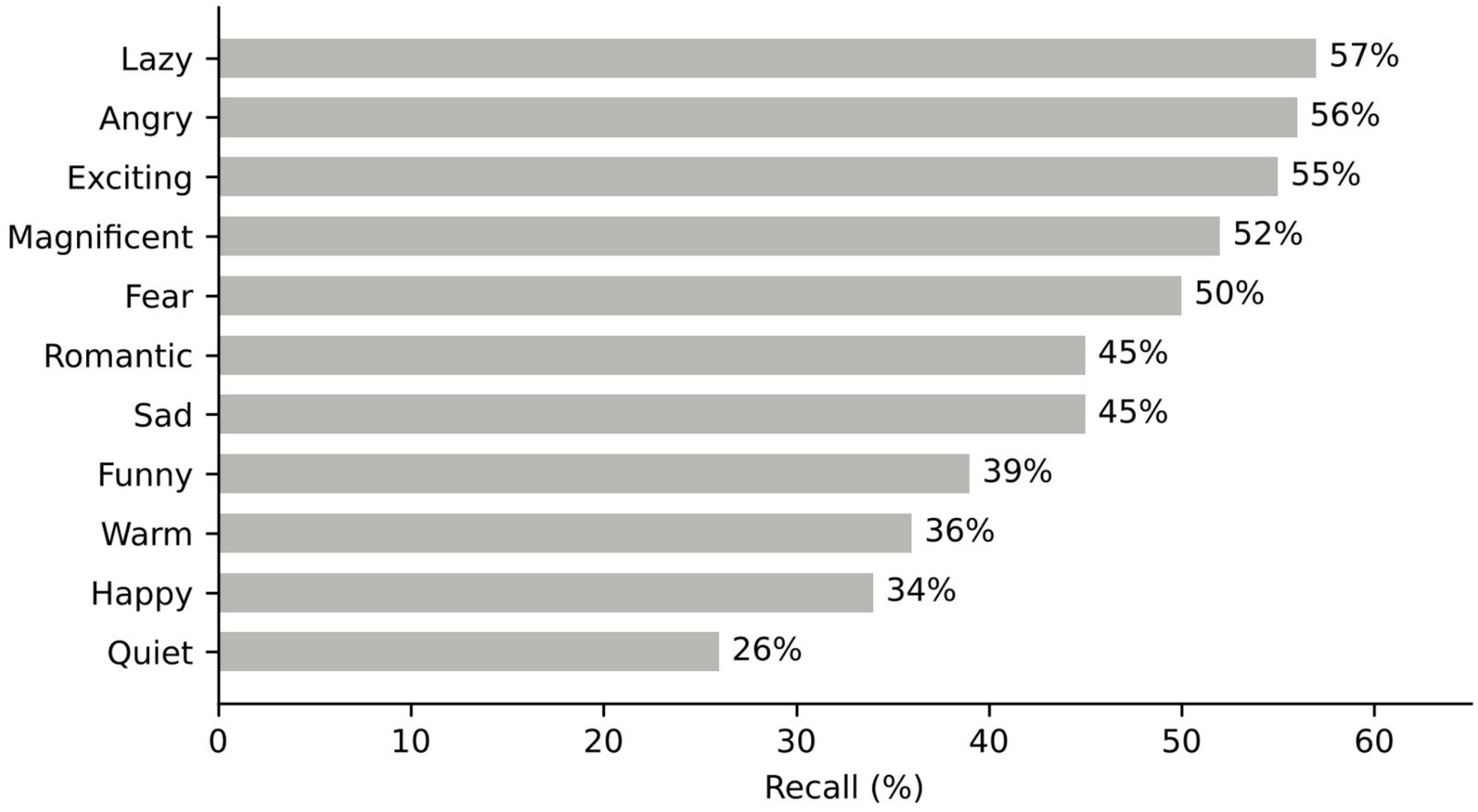

Figure 2. Recall of LightGBM for each emotion on the test set.

The weak results for quiet and happy pieces have different likely causes. Quiet music was confused mainly with sad (41%) and warm (12%) music. All three are low in arousal, so features such as note density and note length may look similar. Quiet was also a small class, with 222 pieces in total. Happy was a larger class, with 783 pieces, but its errors were spread over exciting (25%), warm (17%) and romantic (16%). These labels are all positive in valence, which suggests that the features capture a positive character but not the finer differences between positive emotions.

## 4.4 Genre and generalisation (RQ3)

Emotion and genre were moderately associated (Cramér’s $V = 0.251$), and the same features identified genre with 53.0% accuracy. Supplying the genre label as an additional input made almost no difference to LightGBM (−0.001), although it raised the macro F1 of random forest by 0.030. Table 5 compares performance on each genre when it was included in training and when it was left out.

**Table 5.** Mean macro F1 on each genre when it was included in training (seen) and left out (unseen).

| Model | Seen | Unseen | Retained (95% CI) |
| --- | --- | --- | --- |
| Logistic regression | 0.338 | 0.298 | 88.1% (80.8 to 96.4) |
| Random forest | 0.326 | 0.269 | 82.6% (72.5 to 93.1) |
| Multilayer perceptron | 0.332 | 0.306 | 92.3% (83.7 to 102.0) |
| LightGBM | 0.386 | 0.332 | 86.4% (78.2 to 96.5) |

All four models scored lower on unseen genres, with LightGBM retaining 86.4% of its macro F1. After Holm correction, none of these reductions was statistically significant ($p \geq 0.09$). The wide confidence intervals mean that a moderate drop in performance cannot be excluded.

The last column of Table 5 gives the unseen score as a percentage of the seen score. A value of 100% would mean that nothing was lost when the genre was left out. For LightGBM, the interval runs from 78.2% to 96.5%, so the data are consistent with a loss of anything from about 4% to 22%. The interval for the multilayer perceptron extends above 100% (83.7% to 102.0%), which means that the data do not rule out equal performance. It does not mean that the model improves on unseen genres. The intervals reflect the choice of test pieces only, and not the variation that would come from training the models again.

## 4.5 Valence, arousal and mode

Broad emotional dimensions were easier to recognise than individual emotions. LightGBM separated high from low arousal with 82.1% accuracy (macro F1 0.817), compared with the 58% of pieces that were high in arousal. For valence, accuracy was 82.9% (macro F1 0.723). This second figure should be read with care, because about 81% of the pieces had positive valence and a model that always predicted positive would score almost as highly.

The use of major and minor keys also followed a clear pattern. Major keys were most common in romantic (87.0%) and happy (82.8%) pieces, and least common in angry (51.2%) and fearful (47.4%) pieces.

# 5. Discussion

The results give a positive answer to the first research question. With 63 interpretable features and about 4,000 training pieces, LightGBM reached more than three times the macro F1 of the genre-only baseline. This suggests that the features capture something about emotion beyond the style of the music. LightGBM also scored higher than the multilayer perceptron, which is consistent with earlier findings that tree-based models work well on tables of features [8], although the small test set calls for caution.

On the second question, instruments and harmony added the most to the basic features. This is plausible, because they describe the texture and colour of the music, which the basic features largely miss. Still, we should not read too much into this result. The instruments in a MIDI file may reflect the person who prepared it or the source it came from, as well as the emotion of the piece.

We cannot yet give a firm answer to the third question. The models kept most of their performance on unseen genres, which is encouraging, but the sample was too small to distinguish a small drop from no drop at all. A larger test set is needed to settle this point.

The errors were also informative. Many of the frequent mistakes involved emotions that listeners might themselves confuse, such as quiet and sad or warm and romantic. This may explain why arousal was easier to recognise than exact emotion. In addition, the greater use of major keys in happy and romantic music agrees with findings from music psychology [5], which gives some confidence that the features measure what they were designed to measure.

# 6. Limitations

This study has several limitations. The most important is its size. The sample represents about 6% of XMIDI, and only 893 pieces were used for testing, so the confidence intervals are wide. Most models were trained with only two random seeds, which gives only a rough indication of how much the results vary between runs. In the unseen-genre experiment, the model settings and feature scaling had been set with all six genres, so the held-out genre was not completely unknown and the loss may be slightly underestimated.

Other limitations concern the data. Exact duplicates were removed, but transposed or rearranged versions of the same piece were not detected. If two versions fell in the training and test sets, the scores could be too high. The assignment of labels to valence and arousal was our own judgement. Finally, all results come from one dataset and may not apply to other collections.

The use of a single emotion label for a whole piece also has consequences. Music often changes in character, for example from a calm opening to an energetic chorus. A single label hides these changes, and features averaged over the whole piece blend the sections together. Some apparent errors may therefore be reasonable descriptions of part of a piece, and the scores may understate what the models can recognise. Future work could label and analyse shorter sections, allow more than one emotion for each piece, or follow valence and arousal over time.

# 7. Conclusion

This study investigated whether machine learning models can recognise 11 emotions in MIDI music from 63 interpretable features. LightGBM achieved the best performance, with an accuracy of 44.6% and a macro F1 of 0.449, more than three times that of a genre-only baseline. Instrument and harmony features gave the largest improvements over basic features, and arousal was recognised more reliably than individual emotions. The models also retained most of their performance on genres absent from training.

These findings indicate that interpretable MIDI features capture emotional information beyond genre alone. However, the small test set produced wide confidence intervals, and the results come from a single dataset. They should therefore be treated as preliminary. We have since applied the method to the full XMIDI collection, and those results will be reported separately. Future work should test whether the findings hold on other emotion-labelled datasets.

# Declarations

**Data availability.** The XMIDI dataset [3] is freely available from its authors at https://github.com/xmusic-project/XMIDI_Dataset.

**Code availability.** The analysis code is not publicly available at present. It may be requested from the corresponding author.

**Funding.** This research received no external funding.

**Author contributions.** Abiola Mayokun Aderoju: conceptualisation, methodology, software, formal analysis, writing – original draft. Great Linus Etim: methodology, validation, writing – review and editing. Adekunle Oyewumi Ojewande: methodology, validation, writing – review and editing. Mba Obasi Odim: supervision, writing – review and editing.

**Competing interests.** The authors declare no competing interests.

**Ethics.** This study used a public dataset of MIDI files and involved no human participants.

**Use of AI tools.** The authors used Claude (Anthropic) and ChatGPT (OpenAI) to draft and edit the text of this paper. AI tools also assisted with parts of the analysis code. The authors reviewed the text, code and results and take full responsibility for the content.

# Appendix A. Feature definitions

The melody is the highest pitched note at each onset, with onsets rounded to 10 ms. The harmony features are measured at 20 to 400 evenly spaced points, about four per second in shorter pieces; files with more than 40,000 notes use at most 200 points. The beat length is taken from the tempo and time signature in the file.

**Table A1.** Definitions of the 63 features.

| Group | Feature | Definition |
| --- | --- | --- |
| Basic | Duration | Length of the piece (s) |
| Basic | Note count | Number of pitched (non-drum) notes |
| Basic | Drum note count | Number of drum notes |
| Basic | Total note count | Pitched notes plus drum notes |
| Basic | Note density | Pitched notes divided by duration |
| Basic | Drum density | Drum notes divided by duration |
| Basic | Mean pitch | Mean MIDI pitch number |
| Basic | Minimum pitch | Lowest pitch |
| Basic | Maximum pitch | Highest pitch |
| Basic | Pitch range | Highest minus lowest pitch |
| Basic | Pitch SD | Standard deviation (SD) of pitch |
| Basic | Distinct pitches | Number of different pitches used |
| Basic | Mean velocity | Mean MIDI velocity (loudness) |
| Basic | Velocity SD | SD of velocity |
| Basic | Minimum velocity | Lowest velocity |
| Basic | Maximum velocity | Highest velocity |
| Basic | Mean note length | Mean of note end minus note start (s) |
| Basic | Median note length | Median note length (s) |
| Basic | Note length SD | SD of note length (s) |
| Basic | Shortest note | Minimum note length (s) |
| Basic | Longest note | Maximum note length (s) |
| Basic | Mean tempo | Mean tempo in beats per minute, weighted by time |
| Basic | Mean melodic interval | Mean absolute step between successive melody notes (semitones) |
| Basic | Leap rate | Share of melodic steps larger than 7 semitones |
| Basic | Instrument count | Number of pitched instrument tracks |
| Basic | Drum track count | Number of drum tracks |
| Basic | Sustain events | Number of sustain pedal messages (controller 64) |
| Key | Major mode | 1 if the best-matching key is major, otherwise 0 |
| Key | Key strength | Highest correlation between the pitch-class histogram, weighted by note length, and the 24 key profiles |
| Key | Key clarity | Highest minus second-highest key correlation |
| Key | Modality score | Best major correlation minus best minor correlation |

| Group | Feature | Definition |
| --- | --- | --- |
| Key | Pitch-class entropy | Entropy of the pitch-class histogram, divided by log2(12) |
| Key | Chromaticism | Share of note time outside the scale of the detected key |
| Harmony | Mean polyphony | Mean number of notes sounding at the sampled points |
| Harmony | Silence ratio | Share of sampled points with no pitched note |
| Harmony | Harmonic density | Mean number of different pitch classes where at least one note sounds |
| Harmony | Dissonance ratio | Share of simultaneous intervals in interval classes 1 and 6 (semitone and tritone) |
| Harmony | Consonance ratio | Share of simultaneous intervals in interval classes 3, 4 and 5 (thirds, sixths, fourths and fifths) |
| Rhythm | Onset density | Distinct note onsets divided by duration |
| Rhythm | Mean onset interval | Mean time between successive onsets (s) |
| Rhythm | Onset interval variation | SD of the onset intervals divided by their mean |
| Rhythm | Off-beat rate | Share of onsets more than one eighth of a beat from the nearest beat |
| Rhythm | Short-note rate | Share of notes shorter than a quarter of a beat |
| Rhythm | Tempo SD | SD of tempo, weighted by time |
| Rhythm | Tempo changes | Number of tempo changes |
| Rhythm | Time signature | Upper number of the first time signature (4 if none is given) |
| Rhythm | Triple metre | 1 if that number is divisible by 3, otherwise 0 |
| Melody and loudness | Stepwise motion | Share of melodic steps of 1 or 2 semitones |
| Melody and loudness | Repeated notes | Share of melodic steps of 0 semitones |
| Melody and loudness | Upward motion | Share of non-zero melodic steps that rise |
| Melody and loudness | Low pitch | 10th percentile of pitch |
| Melody and loudness | High pitch | 90th percentile of pitch |
| Melody and loudness | Velocity range | Highest minus lowest velocity |
| Melody and loudness | Loudness trend | Correlation between note start time and velocity |
| Instruments | Percussion share | Drum notes divided by all notes |
| Instruments | Instrument families | Number of different instrument families used |
| Instruments | Piano share | Share of pitched notes with General MIDI programs 1–8 |
| Instruments | Guitar share | Programs 25–32 |
| Instruments | Bass share | Programs 33–40 |
| Instruments | Strings share | Programs 41–56 |
| Instruments | Brass share | Programs 57–64 |
| Instruments | Wind share | Programs 65–80 (reed and pipe) |
| Instruments | Synthesiser share | Programs 81–104 |